\documentclass[preprint,a4paper,11pt]{elsarticle}

\usepackage[T1]{fontenc}
\usepackage{lmodern,microtype}
\usepackage{amsmath,amssymb,amsthm}
\usepackage{booktabs,graphicx}
\usepackage{orcidlink}
\usepackage{hyperref}
\usepackage{xurl}

\graphicspath{{Figures/}}
\journal{Sustainable Energy, Grids and Networks}

\hypersetup{hidelinks,
  pdftitle={Where would one more charging socket help? A matching-based case study},
  pdfauthor={Luca Ambrosino, Hong T. M. Chu, Laurent El Ghaoui, Giuseppe C. Calafiore}}

\newtheorem{theorem}{Theorem}[section]
\newtheorem{proposition}{Proposition}[section]

\newcommand{\EffectLo}{0.67}
\newcommand{\EffectHi}{0.84}
\newcommand{\Effect}{0.76}
\newcommand{\Improved}{73}
\newcommand{\Holdout}{96}

\newcommand{\WitnessEnergy}{127.0}
\newcommand{\WitnessMinEnergy}{32.6}
\newcommand{\SweepN}{64}
\newcommand{\TrainN}{32}
\newcommand{\TrainHits}{30}
\newcommand{\TargetNorth}{38.93093}
\newcommand{\TargetWest}{77.03106}

\newcommand{\RadiusMid}{2.34}
\newcommand{\RadiusNinety}{2.77}
\newcommand{\RadiusMax}{3.12}

\begin{document}
\begin{frontmatter}

\title{Where would one more charging socket help?\\A matching-based case study}

\author[det]{Luca Ambrosino\,\orcidlink{0009-0000-9613-8896}\corref{cor}}
\ead{luca.ambrosino@polito.it}
\cortext[cor]{Corresponding author.}

\author[cecs,cei]{Hong T. M. Chu}
\ead{hong.ctm@vinuni.edu.vn}

\author[cecs,cei]{\\Laurent El Ghaoui\,\orcidlink{0000-0002-0499-5610}}
\ead{laurent.eg@vinuni.edu.vn}

\author[det,cei]{Giuseppe C. Calafiore\,\orcidlink{0000-0002-6428-5653}}
\ead{giuseppe.calafiore@polito.it}

\affiliation[det]{organization={Dipartimento di Elettronica e Telecomunicazioni, Politecnico di Torino},
                  addressline={Corso Duca degli Abruzzi 24},
                  city={Torino},
                  postcode={10129},
                  country={Italy}}

\affiliation[cecs]{organization={College of Engineering and Computer Science, VinUniversity},
                   addressline={Vinhomes Ocean Park, Gia Lam District},
                   city={Hanoi},
                   country={Vietnam}}

\affiliation[cei]{organization={Center for Environmental Intelligence, VinUniversity},
                  addressline={Vinhomes Ocean Park, Gia Lam District},
                  city={Hanoi},
                  country={Vietnam}}

\begin{abstract}
To decide where to add a public charging socket for electric vehicles, planners need to know which drivers would gain access and how much energy they could receive before they leave. For each booking request, we identify ports within the driver's travel limit that have a compatible connector and charge a tariff within the session budget. When a batch of requests cannot be served in full, a single search identifies both the drivers competing for too few ports and every existing port where adding an identical socket would admit another request. A simpler count gives the exact shortfall when drivers can be ordered by price limit so that each driver's options include those of all preceding drivers.
We apply the method to an archived network in Washington, District of Columbia, selecting a site on one set of simulated requests and evaluating it on another. With a two-kilometre travel limit, a third socket there admitted one more driver in 73 of 96 test batches, against none at a matched comparison site. When requests instead originated around two local centres, the few unserved drivers had no acceptable port at all, and the test correctly found no site worth duplicating. Behind an assumed 14.4-kilowatt connection, the third socket raised the energy delivered over six hours but completed fewer charges, whereas a 21.6-kilowatt connection improved both. The method thus shows a planner where an extra socket would be booked and whether its connection could deliver the energy those bookings require.
\end{abstract}


\end{frontmatter}

\section{Introduction}\label{sec:intro}

A city can have public charging ports standing idle while several drivers compete for the same two sockets. For a driver who needs fast charging, a nearby slow port offers little help, and even a suitable port may be too far away or charge more than the driver is willing to pay. As electric car ownership and public charging grow \cite{IEA2026}, planners face a practical question about the infrastructure already in place. If there is money for one more socket, where would it give someone a charging opportunity they would otherwise miss?

Planning models have approached this question at several scales. Campa{\~n}a et al.\ size facilities under urban traffic flows \cite{Campana2021}, while Parent et al.\ draw on observed sessions and trips to study station expansion in Montreal \cite{Parent2024}. Rizopoulos and Gkiotsalitis link investment to electric bus schedules and energy prices \cite{Rizopoulos2025}, and Raviprabhakaran et al.\ consider traffic, land use and substation capacity when planning chargers and distribution network upgrades \cite{Raviprabhakaran2026}. Two studies come especially close to the decision considered here. Schettini et al.\ evaluate successive charger additions by the extra demand they cover per unit of investment \cite{Schettini2023Expansion}, and Wang et al.\ use demand scenarios and grid constraints to decide when to expand an existing site or open a new one \cite{Wang2025Expansion}. We work at the level of individual bookings, where it is possible to identify the drivers competing for the same ports and the sites at which one additional socket would let another driver book.

A reservation platform offers a way to answer that question. Liuzza et al.\ study online allocation in a corporate car park \cite{Liuzza2026}, and Zhang et al.\ allocate shared parking and charging spaces while accounting for drivers who miss their bookings \cite{Zhang2025}. For a platform that collects travel limits, connector requirements and session budgets, the offers open to each driver can be represented as links between vehicles and ports. Our companion paper uses this representation to study who benefits when a dispatcher assigns ports jointly and whether those gains justify a short wait for booking confirmation \cite{TitsCompanion2026}. Here we use it to identify shortages before making an investment. Classical matching theory explains how to find a group whose drivers collectively have too few acceptable ports \cite{Hall1935,LovaszPlummer1986}. The same search evaluates every existing port as a candidate for an identical additional socket, even when admitting another driver would require moving an existing reservation.

A booking gives a driver access to a socket, but the power available behind that socket determines how much energy the driver can receive before departure. This distinction matters when uncoordinated charging strains local distribution equipment \cite{ClementNyns2010,Bragatto2023}, or when a site uses power sharing so that it can host more sockets than its connection can supply at their individual ratings \cite{Lee2021ACN}. Nijenhuis et al., for example, schedule a charging hub subject to a congestion limit \cite{Nijenhuis2025}. In the planning decision considered here, adding a socket can keep the connection busy after a shorter session ends, even as the drivers who were charging together take longer to finish.

Section~\ref{sec:model} develops the tests for locating a shortage and identifying the sites where another socket would help. We then apply them to an archived public charging inventory in Washington, District of Columbia (Section~\ref{sec:data}). We select a site on one set of simulated requests and use separate batches to examine how its performance changes with drivers' travel limits, with street routing and with the power shared at the site (Section~\ref{sec:plan}). Section~\ref{sec:discussion} concludes the paper, considering what an operator would need to observe before using this procedure for an investment decision.

\section{Acceptable pairs and shortage diagnostics}\label{sec:model}

\subsection{The graph of acceptable pairs}

Consider one round of bookings in which \(N\) vehicles request a charge and \(M\) ports are available. A \emph{port}, or socket, can serve one vehicle in the round, while a \emph{site} may host several ports. Driver \(j\) requests \(q_j>0\) kilowatt-hours (kWh), can travel up to \(r_j\) kilometres and sets a budget of \(b_j\) dollars for the electricity. The highest acceptable tariff is therefore \(\rho_j=b_j/q_j\) dollars per kWh. Port \(i\) posts a tariff \(p_i\) and lies at distance \(d_{ij}\) from the driver's origin. Let \(h_{ij}\) equal one if the connector and site access rules allow that vehicle to use the port, and zero otherwise. The pair is \emph{acceptable} when
\begin{equation}
 A_{ij}=h_{ij}\,\mathbf{1}\{d_{ij}\le r_j\}\,\mathbf{1}\{p_i\le\rho_j\}=1 .
 \label{eq:edges}
\end{equation}
The indicator \(\mathbf{1}\) is one when the condition in braces holds and zero otherwise. The physically accessible ports form the set \(\mathcal R_j=\{i:h_{ij}=1,\ d_{ij}\le r_j\}\). The ports whose tariffs fall within the driver's budget form \(\mathcal B_j=\{i:p_i\le\rho_j\}\), since the bill for the requested energy is \(p_iq_j\). The driver can reserve any port in their intersection \(\mathcal A_j=\mathcal R_j\cap\mathcal B_j\). A set of bookings is thus a \emph{matching} in a bipartite graph, a graph with vehicles on one side and ports on the other. Each booking uses an acceptable edge, and no two bookings use the same vehicle or port \cite{TitsCompanion2026}.
The platform first serves as many drivers as possible. Among the matchings of that maximum size \(K^\star\), it minimises the sum of the generalised costs of the booked pairs, where the cost in dollars of assigning vehicle \(j\) to port \(i\) is
\begin{equation}
 c_{ij}=a\,d_{ij}+p_iq_j+v\,(w_i+60\,q_j/P_{ij}).
 \label{eq:cost}
\end{equation}
Here \(a\) is the cost per kilometre of distance to the port and \(v\) the value of a minute spent waiting or charging. The expected wait \(w_i\) is in minutes, and \(P_{ij}\) is the lower of the vehicle's and the port's power ratings, in kilowatts (kW), so that \(60q_j/P_{ij}\) is the charging time in minutes at that power. Only the electricity bill counts towards the session budget. The cost weights affect which maximum matching the platform uses, while the maximum number of bookings depends solely on the acceptable pairs. We find \(K^\star\) using the Hopcroft--Karp algorithm \cite{Hopcroft1973}. The cost calculation is a weighted assignment problem, for which the Hungarian method is the classical algorithm \cite{Kuhn1955,Burkard2009}. In our rectangular assignment implementation \cite{Crouse2016}, each driver has a private dummy port representing an unserved request. Its penalty exceeds the largest possible sum of real booking costs, so the solver first maximises the number served and then chooses the least expensive assignment of that size. Section~\ref{sec:power} examines how charging times change when several of the reserved ports share a power limit.

\begin{theorem}[Full service]\label{theorem:feasibility}
For any group \(S\) of vehicles, let \(\Gamma(S)=\bigcup_{j\in S}\mathcal A_j\) be the ports available to at least one member. Every vehicle can reserve an acceptable port if and only if
\begin{equation}
 |\Gamma(S)|\ge |S|\qquad\text{for every group of vehicles }S.
 \label{eq:hall}
\end{equation}
\end{theorem}
\begin{proof}
Under the charging rules in~\eqref{eq:edges}, serving everyone is equivalent to finding a matching that covers every vehicle. Hall's marriage theorem \cite{Hall1935,LovaszPlummer1986} gives precisely condition~\eqref{eq:hall} for such a matching to exist.
\end{proof}

A group that violates~\eqref{eq:hall} is a \emph{witness} to the shortage because its members can identify all the ports open to them and count how many are missing. Three drivers whose only options are the same two sockets provide a witness even in a city with hundreds of vacant ports.

\subsection{Two counts for planning}

Two simpler counts help interpret the full-service condition. The first uses only the number of choices open to each driver.

\begin{proposition}[A sufficient count of acceptable ports]\label{proposition:budget_sufficient}
Order the vehicles from fewest to most acceptable ports. If the vehicle in position \(k\) has at least \(k\) options for each \(k=1,\dots,N\), every vehicle can be served. In particular, \(N\) acceptable ports per vehicle suffice.
\end{proposition}
\begin{proof}
Reserve ports in the stated order. By the time the \(k\)th vehicle chooses, earlier vehicles have taken at most \(k-1\) of its options, leaving at least one available.
\end{proof}

The number of acceptable ports is a vehicle's \emph{degree} in the graph, so we call this the degree count. Counting the two requirements separately can be misleading. If two drivers can both reach ports 1 and 3 and both have the budget for ports 1 and 2, each can name two reachable ports and two within budget. Their only acceptable port, however, is port~1.

The second count asks how many distinct ports are open to the drivers with the lowest price limits. After ordering drivers by their unit-price caps, we call the first \(k\) drivers the \emph{prefix} of length \(k\).

\begin{theorem}[The prefix condition in price-cap order]\label{theorem:necessary_condition}
Order the vehicles so that \(\rho_1\le\cdots\le\rho_N\), breaking ties in a fixed order. The following prefix inequalities are necessary for full service. They are also sufficient when the acceptable sets are nested in that order, meaning \(\mathcal A_1\subseteq\cdots\subseteq\mathcal A_N\).
\begin{equation}
 \left|\bigcup_{j=1}^{k}\mathcal A_j\right|\ge k
 \qquad (k=1,\dots,N).
 \label{eq:feas_condition}
\end{equation}
\end{theorem}
\begin{proof}
In a full assignment the first \(k\) drivers occupy \(k\) distinct ports from the union in~\eqref{eq:feas_condition}, which proves necessity. For sufficiency under nesting, consider any nonempty group \(S\) and let \(m\) be its largest index. Since \(m\) belongs to the group and its acceptable set contains those of the other members, \(\Gamma(S)=\mathcal A_m\). This is also the union for the prefix of length \(m\), so~\eqref{eq:feas_condition} gives \(|\Gamma(S)|\ge m\ge |S|\). Theorem~\ref{theorem:feasibility} now gives full service.
\end{proof}

A tariff within one driver's cap also meets every higher cap, so the sets \(\mathcal B_j\) are always nested in price-cap order. The acceptable sets inherit this property if all drivers have the same physically accessible ports, but differences in travel range or connector requirements can break it. For example, suppose three drivers in price-cap order can use \(\{1,2\}\), \(\{3\}\) and \(\{3\}\), respectively. The prefix unions contain 2, 3 and 3 ports and pass every test in~\eqref{eq:feas_condition}, although the last two drivers still compete for port~3. We use this distinction in Section~\ref{sec:sweep} to examine what tariffs alone would allow if the travel limit were lifted.

\subsection{Locating shortages with alternating paths}\label{sec:diagnosis}

A maximum matching tells a dispatcher how many requests can be accepted. A planner can use the same matching to find the drivers who compete for too few ports. Begin with one unserved driver and follow each acceptable edge outside the matching to a port, then follow that port's booking back to its driver. Repeat from each newly reached driver. This search traces \emph{alternating paths}, along which unused and booked edges alternate. Reaching a free port would give an \emph{augmenting path}, since switching the bookings along it would serve one more driver, which is impossible in a maximum matching \cite{Hopcroft1973,LovaszPlummer1986}. Every port reached is therefore booked by a distinct driver reached in the search. These drivers and the starting driver together have exactly one fewer acceptable port than members, giving a witness to~\eqref{eq:hall}.

\begin{proposition}[Adding an identical port]\label{prop:site}
Given a maximum matching, start an alternating search from all unserved drivers. Adding a copy of an existing port, with exactly the same eligible vehicles, increases the maximum number of bookings by one if and only if the search reaches that port.
\end{proposition}
\begin{proof}
If the search reaches the existing port, it has reached a driver who can use its copy. Extending the path to that driver by the edge to the new port gives an augmenting path and hence one additional booking. Conversely, if service increases, an augmenting path for the old matching must end at the new port, since no such path existed among the old ports. The preceding driver is reachable along old edges and can also use the existing port. If this driver's edge to the existing port is unused, the search can follow it. If the edge is booked, the search reached the driver through that port. Adding one port can increase the matching size by at most one.
\end{proof}

With one maximum matching in hand, the search visits each reachable vehicle and port once and examines each edge at most a constant number of times \cite{Hopcroft1973,LovaszPlummer1986}. It therefore tests all possible copies in one pass through the graph. At a site with different kinds of port, the test applies to the particular kind being added. A new address, connector type or tariff can change which vehicles qualify, as could a minimum charging rate if drivers required one. In those cases the affected edges must be reconsidered. Section~\ref{sec:holdout} checks the two selected sites by solving the assignments again.

\section{Washington data and simulation design}\label{sec:data}

We matched the Washington station addresses to records in the archived United States Department of Energy inventory \cite{AFDCstations,census_geocoder,opencage,PlanningArchive2026}. The files were archived in October 2026, although the original agency extraction date is unknown. All 334 Washington records matched public stations. Grouping records at the same coordinates gives 251 sites with 1,053 ports. Of these, two offer Level~1 alternating-current (AC) charging, 988 offer Level~2 AC charging and 63 offer direct-current (DC) fast charging. We use 1.4, 7.2 and 50~kW, respectively, as representative ratings for the three classes \cite{USA_charger_types}. Ports at the same site share a tariff and an expected wait. In the booking experiments every vehicle can use every port class at its modelled rating, so travel and price determine which pairs are acceptable. This assumption also lets us examine the effect of travel separately from differences in equipment.

Each simulated \emph{layout} consists of one batch of 527 requests, roughly one request per two installed ports, together with the site tariffs and waits for that batch. We draw origins from a normal distribution centred on the mean coordinates of the station records, with a standard deviation of 2.5~km along each axis, keeping only points within the convex hull of the sites (the smallest convex region containing them). Requested energy and unit-price caps are independent and uniformly distributed over 20--60~kWh and \$0.40--0.60/kWh, respectively. For each site we draw a tariff uniformly between \$0.303 and \$0.530/kWh, using published United States charging prices as a guide \cite{USA_charge_price}, and an expected wait uniformly between zero and 15~minutes. Independent random draws for the travel study, site selection and subsequent evaluation keep the test batches separate from those used to choose a site.

For the cost calculation we use \(a=\$2.52\) per kilometre of one-way distance and \(v=\$0.224\) per minute at the station, as in the companion study \cite{TitsCompanion2026}. The distance weight represents both directions of a charging trip. At an assumed urban speed of 22~km/h, the United States Department of Transportation's values for personal travel time and light-duty vehicle operating cost give approximately this amount \cite{USDOTtime2026}. Time at the station is valued separately, at the equivalent of \$13.44 per hour. These are scenario values and affect which drivers are assigned to particular ports when several assignments serve the same number.

The main analysis measures one-way distance in a straight line. For the routing comparison we use the District Department of Transportation's Roadway Block network \cite{DDOTblocks}, which gives 24,772 directed links between 8,638 street endpoints. We connect each origin and site to the nearest endpoint and add these two access distances to the shortest permitted street route between them. A pair is ineligible if there is no such route. The second street convention connects origins and sites to the nearest endpoint in the largest \emph{strongly connected component}, the set of 8,505 endpoints from which each of the others can be reached in the permitted direction. Both conventions apply the same one-way distance limit as the straight-line analysis.\label{sec:roads}

\begin{figure}[t]
  \centering
  \includegraphics[width=\linewidth]{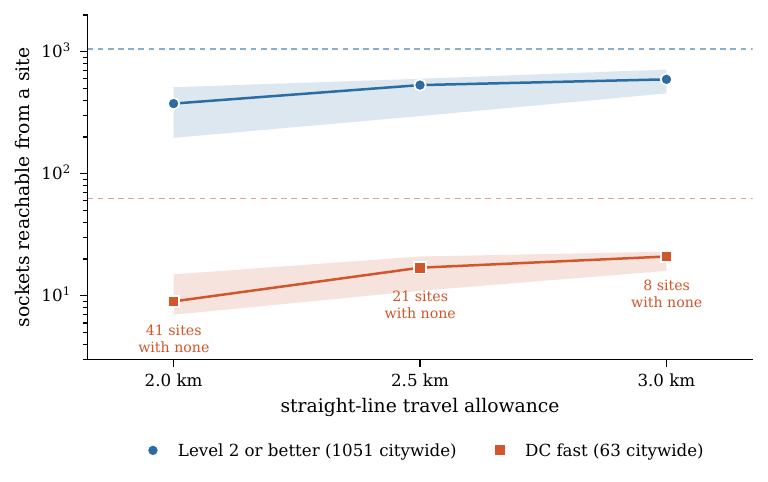}
  \caption{Ports within straight-line reach of each of the 251 archived Washington sites for a driver who can use Level~2 or DC fast charging and for one who requires DC fast charging. Markers show medians, bands span the 25th to 75th percentiles and dashed lines mark the citywide totals. Labels give the number of starting sites with no fast port in range.}
  \label{fig:power-access}
\end{figure}

The inventory also lets us ask what a travel limit means for a driver who needs fast charging. Figure~\ref{fig:power-access} takes each of the 251 site locations in turn as a starting point and counts the ports within a straight-line radius, before considering prices or competing requests. For a driver able to use both Level~2 and DC fast ports, the median count falls from 594 at 3~km to 376 at 2~km. For a driver who requires DC fast charging it falls from 21 to nine. All 63 fast ports are concentrated at 11 sites, and the shorter radius leaves 41 starting locations without any fast port in range, compared with eight at 3~km. This is a measure of geographical access by equipment class. The assignment experiments below use the common compatibility assumption described above.

\section{Results for one additional port in Washington}\label{sec:plan}

\subsection{Travel range required for full service}\label{sec:sweep}

To see when travel is the binding constraint, we vary the radius while keeping the requests and site tariffs fixed within each of \(\SweepN\) independent layouts. We also shift every driver's unit-price cap by the same amount, preserving the order of the drivers and the \$0.20/kWh width of the band. The five band centres are \$0.42, \$0.46, \$0.50, \$0.55 and \$0.60/kWh. We test seven finite radii and an unlimited range. Between any two consecutive vehicle-to-site distances the acceptable pairs stay the same, so a search over those distances gives the smallest radius that permits full service. We call this the \emph{critical radius} and set it to infinity if the tariffs preclude full service even with unlimited travel.

Under the common compatibility assumption, removing the travel limit leaves each driver with exactly the ports within budget, \(\mathcal A_j=\mathcal B_j\). These sets are nested in price-cap order. Theorem~\ref{theorem:necessary_condition} then gives the number of unserved drivers as the largest shortfall over all prefixes,
\[
 d=\max\bigl\{0,\ \max_{1\le k\le N}(k-|\mathcal A_k|)\bigr\}.
\]
Indeed, the first \(k\) drivers can fill at most \(|\mathcal A_k|\) ports, so at least \(d\) drivers must go without a booking. Conversely, adding \(d\) artificial ports that everyone can use preserves nesting and makes each prefix satisfy~\eqref{eq:feas_condition}. The resulting full assignment uses at most \(d\) artificial ports, leaving at least \(N-d\) drivers at real ones. With unlimited range, this shortfall was zero in all 64 layouts at all five price-cap settings. At finite radii we first check the degree count in Proposition~\ref{proposition:budget_sufficient} and compute a maximum matching whenever the count is inconclusive.

\begin{table}[htbp]
\centering\small\setlength{\tabcolsep}{4pt}
\caption{Full service in the same \SweepN{} Washington layouts at the nominal price caps of \$0.40--0.60/kWh. \emph{Full} counts layouts in which every driver can book. Percentages have pointwise exact 95\% binomial confidence intervals. \emph{No isolated driver} counts layouts in which each driver has at least one acceptable port. \emph{Degree} counts those certified by Proposition~\ref{proposition:budget_sufficient}, and \emph{mean deficit} is the average number of unserved drivers.}
\label{tab:frontier}
\begin{tabular}{rrrrrr}
\toprule
Radius (km) & Full & Full (\%) [interval] & No isolated driver & Degree & Mean deficit\\
\midrule
1.5 & 0 & 0.0 [0.0, 5.6] & 0 & 0 & 33.48 \\
2.0 & 1 & 1.6 [0.0, 8.4] & 15 & 0 & 5.95 \\
2.5 & 42 & 65.6 [52.7, 77.1] & 45 & 0 & 0.50 \\
3.0 & 60 & 93.8 [84.8, 98.3] & 60 & 36 & 0.06 \\
3.5 & 64 & 100.0 [94.4, 100.0] & 64 & 64 & 0.00 \\
4.0 & 64 & 100.0 [94.4, 100.0] & 64 & 64 & 0.00 \\
5.0 & 64 & 100.0 [94.4, 100.0] & 64 & 64 & 0.00 \\
$\infty$ & 64 & 100.0 [94.4, 100.0] & 64 & 64 & 0.00 \\
\bottomrule
\end{tabular}
\end{table}

Under the nominal price caps, the critical radius had a median of \RadiusMid{}~km, a 90th percentile of \RadiusNinety{}~km and a maximum of \RadiusMax{}~km. The 2~km case illustrates why it matters who can use which port. In 15 layouts every driver had at least one option, yet only one of those layouts admitted a booking for everyone. In the other 14, drivers who checked only their own options would have missed the shortage. At 3~km the degree count certified 36 of the 60 layouts that could serve everyone, and at 3.5~km it certified all 64. By comparison, requiring every driver to have at least 527 choices certified none at any finite nominal radius. The exact binomial intervals in Table~\ref{tab:frontier} describe uncertainty across independent layouts drawn from this demand model \cite{Clopper1934}. Even 64 successes in 64 layouts give a lower 95\% confidence limit of 94.4\%.

\begin{figure}[htbp]
\centering
\includegraphics[width=.98\linewidth]{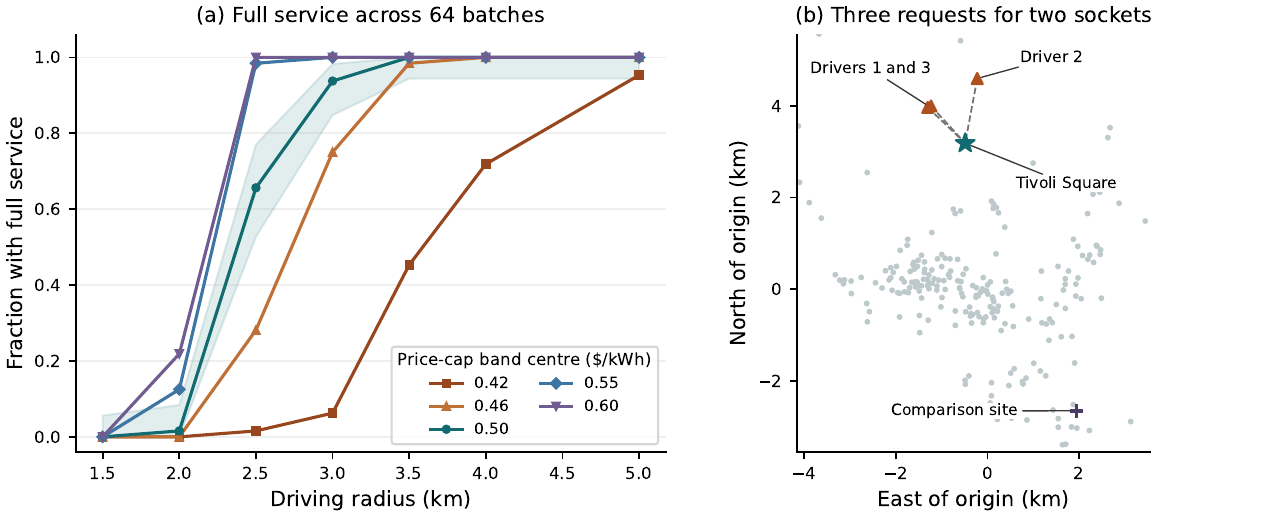}
\caption{Full service and site selection in Washington. Panel (a) shows the proportion of layouts admitting bookings for all drivers at each radius. The curves give the centres of the price-cap bands in dollars per kWh, and the shading shows pointwise 95\% binomial intervals for the nominal band. In panel (b), dashed lines link three drivers to the only site within range and budget for each of them. Drivers 1 and 3 start about 80 metres apart. Grey points mark other sites, and the plus sign marks the comparison site.}
\label{fig:planning}
\end{figure}

The effect of additional travel range also depends on the price caps (Fig.~\ref{fig:planning}a). With the lowest band, centred at \$0.42/kWh, 61 of 64 layouts could serve everyone at 5~km. The other three had enough ports within budget across the city, but some drivers needed to travel farther to reach them, and the largest critical radius was 6.42~km. In the highest band, increasing the radius from 2 to 2.5~km raised the number of fully served layouts from 14 to all 64. The same distance standard can therefore give quite different coverage depending on the tariffs drivers will accept.

\subsection{Site selection and a shortage witness}\label{sec:witness}

We select a site assuming a 2~km straight-line limit and the nominal price-cap band. All 245 existing sites with a Level~2 port are candidates. On each of \TrainN{} new layouts, a site receives one vote if an alternating search from the unserved drivers reaches a Level~2 port there. By Proposition~\ref{prop:site}, this is equivalent to asking whether one additional identical socket would admit another driver. The highest count, \TrainHits{} of \TrainN{}, belongs to Tivoli Square at 1345 Park Road Northwest (\(\TargetNorth^\circ\) north, \(\TargetWest^\circ\) west). The District's 2023 deployment plan lists two Level~2 ports at that address \cite{DDOTDeployment2023}. A federal registry search on 22 November 2026 returned no entry for the archived station identifier or for an electric station within 0.1 mile of those coordinates \cite{TivoliRegistry2026}. We use the address as a historical example. Its operating status and electrical capacity would both need to be verified for a present-day project.

For comparison we chose a second site at least 1~km from Tivoli Square and outside the set of sites accessible to the group illustrated in Fig.~\ref{fig:planning}b. Among those candidates we matched first on installed port count and then on distance from the centre of the study area. The resulting site, at 1015 Second Place Southeast, also had two Level~2 sockets. An extra socket there would have admitted no further drivers on the \TrainN{} selection layouts. We retained both sites for the independent evaluation.

One selection layout shows how the shortage arises. Every driver had an acceptable port, yet even a maximum matching left eight of the 527 requests unserved. Starting from one of them, the search found three drivers requesting \WitnessEnergy{}~kWh between them (Table~\ref{tab:witness}). Each could reach two or three sites, but Tivoli Square was the only one within each driver's budget. Its two sockets carried the same simulated tariff of \$0.346/kWh. Each driver could reasonably have expected to charge there without knowing that two others were relying on the same pair of sockets.

\begin{table}[htbp]
\centering\small
\caption{Three simulated requests competing for the two target sockets on one selection layout. The budget is the requested energy times the driver's unit-price cap. \emph{Within range} counts distinct sites before applying the tariff cap, and \emph{eligible} counts sites after applying it.}
\label{tab:witness}
\begin{tabular}{crrrrrr}
\toprule
Driver & Energy & Price cap & Budget & Distance & Within range & Eligible\\
 & (kWh) & (\$/kWh) & (\$) & (km) & (sites) & (sites)\\
\midrule
1 & 32.59 & 0.446 & 14.54 & 1.13 & 3 & 1 \\
2 & 34.95 & 0.433 & 15.13 & 1.44 & 2 & 1 \\
3 & 59.43 & 0.428 & 25.44 & 1.10 & 2 & 1 \\
\bottomrule
\end{tabular}
\end{table}

Lowering the tariff by \$0.05/kWh would reduce the bill for any of the three drivers who booked. All three already qualified, however, so two sockets would still leave at least one request unserved and at least \WitnessMinEnergy{}~kWh unbooked, the size of the smallest request in the group. In this layout a third socket at Tivoli Square raised citywide bookings from 519 to 520, while neither the discount nor the additional socket at Second Place increased the number served.

\subsection{Validation on held-out demand}\label{sec:holdout}

With both locations fixed, we draw \Holdout{} independent evaluation layouts and compare each intervention with the installed network on the same requests, tariffs and waits. An extra Level~2 port inherits the site's tariff, expected wait and 7.2~kW rating. We also test a discount of \$0.05/kWh on the two existing Tivoli Square sockets, subject to a tariff floor of \$0.303/kWh. For each intervention we count the maximum citywide bookings. In a separate calculation we keep the drivers served in the original assignment fixed and find their least-cost bookings under the intervention. This lets us measure any saving to existing customers separately from the service gained by new ones.

\begin{table}[htbp]
\centering\small\setlength{\tabcolsep}{4pt}
\caption{Changes in reservations and cost in \Holdout{} held-out Washington batches of 527 requests, each with a 2~km straight-line limit. Gain is the mean number of extra bookings per batch. \emph{Improved} and \emph{Full} count batches with any increase and with full service, respectively. Deficit is the mean number left unserved, and saving is in dollars per driver served before the intervention.}
\label{tab:intervention}
\begin{tabular}{lrrrrr}
\toprule
Configuration & Gain & Improved & Full & Deficit & Saving\\
\midrule
Installed network & 0.000 & 0 & 2 & 6.32 & 0.000 \\
Add a port at target & 0.760 & 73 & 4 & 5.56 & 0.019 \\
Add a port at comparison site & 0.000 & 0 & 2 & 6.32 & 0.004 \\
Discount target tariff & 0.135 & 11 & 3 & 6.19 & 0.007 \\
\bottomrule
\end{tabular}
\end{table}

At Tivoli Square the additional socket admitted one more driver in \Improved{} of \Holdout{} test batches, compared with none at Second Place. The difference averaged \Effect{} bookings per batch, with a 95\% interval of [\EffectLo, \EffectHi] obtained by resampling the paired batches 5,000 times. The mean number of unserved drivers fell from 6.32 to 5.56, but only two additional batches reached full service, bringing the total from two to four (Table~\ref{tab:intervention}).

The tariff discount worked differently. A lower price could make either of the two existing sockets acceptable to additional drivers, and in 11 batches the network admitted more requests, gaining 0.135 bookings per batch on average. Across the three interventions, previously served drivers saved less than two cents each on average. At this travel limit the main benefit of the third Tivoli socket was the opportunity to book for a driver who otherwise could not.

\subsection{Sensitivity to travel limits and driver origins}\label{sec:travel}

The 2~km limit is an assumption about how far a driver will travel from their origin to a charger. We therefore repeat the comparison on the same 96 test batches with common limits of 2.5 and 3~km, keeping both sites fixed. In a fourth case, drivers in the same batch can have different limits, each drawn independently from 2, 2.5 and 3~km with equal probability. These scenarios span a range of possible travel choices without assuming that their frequencies describe Washington drivers.

\begin{figure}[t]
\centering
\includegraphics[width=\textwidth]{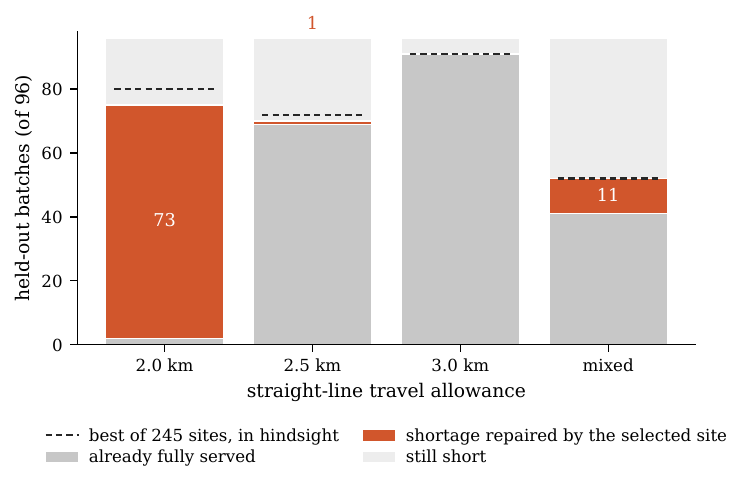}
\caption{Outcomes for 96 held-out batches as the straight-line travel limit changes. Each batch was already fully served, gained one booking at Tivoli Square, or remained short with no gain there. The dashed line marks where the gain segment would end for the best single site chosen after seeing all 96 batches at that travel limit. A batch that gains one booking may still leave other drivers unserved.}
\label{fig:radius}
\end{figure}

\begin{table}[htbp]
\centering\small
\caption{Sensitivity to the travel limit in the 96 held-out Washington batches. The site columns count batches gaining one booking. The best of 245 eligible sites is identified in hindsight separately for each row. The last column gives the percentage of batches gaining a booking at the preselected Tivoli Square site and its exact 95\% binomial interval.}
\label{tab:radius}
\begin{tabular}{lrrrrr}
\toprule
Travel limit & Full before & Tivoli & Second & Best of & Tivoli improvement\\
(km) & expansion & Square & Place & 245 sites & (\%) [interval]\\
\midrule
2.0 & 2 & 73 & 0 & 78 & 76.0 [66.3, 84.2] \\
2.5 & 69 & 1 & 0 & 3 & 1.0 [0.03, 5.7] \\
3.0 & 91 & 0 & 0 & 0 & 0.0 [0.0, 3.8] \\
Mixed & 41 & 11 & 0 & 11 & 11.5 [5.9, 19.6] \\
\bottomrule
\end{tabular}
\end{table}

At 2~km, Tivoli Square ranked second among the 245 candidates on the held-out layouts. Its extra socket admitted one more driver in 73 batches, compared with 78 for the best site identified in hindsight and none for 218 sites (Fig.~\ref{fig:radius}). Increasing the radius gave many drivers an alternative within budget. At 2.5~km, 69 batches already had full service, Tivoli Square helped in one of the remaining 27, and the best single site helped in three. At 3~km, 91 batches already had full service, and an additional socket at any of the candidate sites would have left the number served unchanged in the other five. With mixed travel limits, Tivoli Square helped in 11 batches, the highest count among the 245 sites (Table~\ref{tab:radius}).

\paragraph{Where drivers start} A second check varies the origins while keeping the 2~km limit and both sites fixed. We use the package's two-centre demand model \cite{PlanningArchive2026}. We project the station coordinates onto the direction of greatest spatial variation and take the sites at the first and third quartiles of that ordering as centres. A driver is equally likely to be drawn around either centre, with a standard deviation of 1.5~km along each axis and the same restriction to the station footprint as in Section~\ref{sec:data}. We retain the tariffs, price caps, energy requests and waits from the original 96 test batches. With these origins, 88 batches could already serve everyone. Across the other eight, nine requests went unserved and every one of those drivers had no acceptable port. Duplicating a port at any of the 245 sites would therefore have added no bookings. The difference matters for planning. Drivers competing for two usable sockets can benefit from a third, whereas a driver with no usable socket needs a change in location, price or access.

\subsection{Street routing and site choice}

For the street comparison we retain the original origins, the 2~km allowance and both preselected sites. We recompute the acceptable pairs on each of the 96 batches using the two street conventions in Section~\ref{sec:roads}, so a driver now has to fit the street route and its access legs within the same distance allowance.

\begin{table}[htbp]
\centering\small
\caption{Bookings on the same 96 batches under three distance conventions at 2~km. Mean served is the baseline number of bookings out of 527 requests. The last three columns count batches in which the intervention admitted more drivers than the baseline under that same convention.}
\label{tab:routeplan}
\setlength{\tabcolsep}{4pt}
\begin{tabular}{@{}lrrrr@{}}
\toprule
Distance convention & Mean served & Target socket & Comparison & Discount\\
\midrule
Straight line & 520.68 & 73 & 0 & 11 \\
Directed streets & 450.74 & 96 & 0 & 0 \\
Connected street endpoints & 461.27 & 96 & 0 & 0 \\
\bottomrule
\end{tabular}
\end{table}

Switching from straight-line to directed street distances reduced mean baseline service from 520.68 to 450.74 drivers per batch (Table~\ref{tab:routeplan}). Attaching origins and sites to the main connected component raised this to 461.27, since some pairs that lacked a directed path between their nearest endpoints could now be connected. Under both street conventions there were unserved drivers in every batch. The third Tivoli socket admitted one more driver in each of the 96 batches, while neither the Second Place socket nor the Tivoli discount added a booking. For each street convention the exact 95\% binomial interval for the probability of Tivoli Square outperforming Second Place on a simulated batch is [96.2\%, 100\%]. Both comparisons use the same 96 batches.

Thus the ordering of these two sites survived the change in routing, although the estimated citywide shortage was much larger on the street network. A planner using this calculation to estimate unmet demand would need to verify how drivers approach actual station entrances, particularly on one-way streets.

\subsection{Energy delivered under a shared connection}
\label{sec:power}

We next follow the vehicles that would actually use the third Tivoli socket, returning to the 96 straight-line batches at 2~km. In each batch we keep the two drivers originally assigned there by the least-cost maximum matching. If a third socket would allow one more driver to book, we find the shortest sequence of reassignments that makes this possible, breaking ties by driver index. In 72 batches an unserved driver could plug directly into the new socket. In one batch a driver already booked elsewhere moved to Tivoli, freeing a port for someone who was unserved. In the remaining 23 batches only the original two drivers charged at Tivoli.

We hold these bookings fixed and ask how much energy each driver receives within four, six or eight hours of plugging in. All drivers arrive together after travel and waiting, and a socket that becomes free takes no further bookings during the batch. Each socket can supply up to 7.2~kW. With an assumed 14.4~kW available to charging, two vehicles can draw their full power, but three receive 4.8~kW each until the first finishes. Power released at a completion is redistributed equally among vehicles still charging, up to 7.2~kW each. The alternative 21.6~kW connection can supply all three at full power throughout. We neglect losses and hold the rates constant between completions. A 20--60~kWh request takes about 2.8--8.3 hours at 7.2~kW, which motivates the three departure windows. Neither the windows nor the available power was measured at Tivoli Square.

\begin{figure}[t]
\centering
\includegraphics[width=\textwidth]{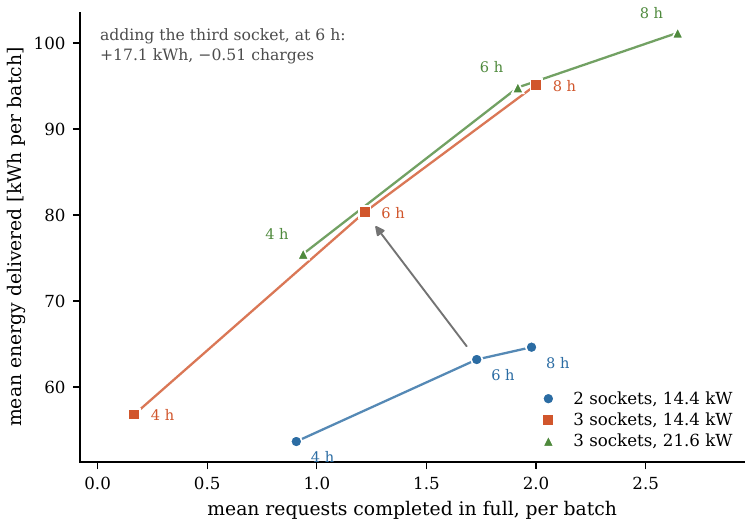}
\caption{Mean energy delivered and mean requests completed per test batch at Tivoli Square under the three assumed socket and connection configurations. Each point gives one departure window of four, six or eight hours. At six hours the third socket on the 14.4~kW connection delivers more energy but completes fewer requests, while the 21.6~kW connection allows gains on both measures.}
\label{fig:power}
\end{figure}

\begin{table}[htbp]\centering
\caption{Requests completed in full and energy delivered at Tivoli Square, averaged over all 96 test batches. Windows start at plug-in and energy includes partial charges. All active sockets share the available power equally, up to 7.2~kW each.}
\label{tab:tivoli-power}
\begin{tabular}{rr rr rr rr}\toprule
& & \multicolumn{2}{c}{4 hours} & \multicolumn{2}{c}{6 hours} & \multicolumn{2}{c}{8 hours}\\
\cmidrule(lr){3-4}\cmidrule(lr){5-6}\cmidrule(lr){7-8}
Sockets & Site kW & Full & kWh & Full & kWh & Full & kWh\\\midrule
2 & 14.4 & 0.91 & 53.7 & 1.73 & 63.2 & 1.98 & 64.6 \\
3 & 14.4 & 0.17 & 56.8 & 1.22 & 80.3 & 2.00 & 95.1 \\
3 & 21.6 & 0.94 & 75.5 & 1.92 & 94.8 & 2.65 & 101.2 \\
\bottomrule\end{tabular}
\end{table}

At six hours, sharing 14.4~kW across three sockets delivered 17.1~kWh more per batch on average than the two-socket configuration, with a paired 95\% interval of [14.7, 19.6]~kWh. Yet mean completions fell from 1.73 to 1.22, a reduction of 0.51 requests per batch [0.35, 0.67] (Fig.~\ref{fig:power} and Table~\ref{tab:tivoli-power}). While all three vehicles charged, equal sharing slowed the two original sessions. Later, the third vehicle could use power that the site would otherwise have left idle. Five drivers on the new socket finished within six hours, while 54 original customers who would previously have finished by then still had energy outstanding. Among the 146 original customers in the 73 batches that admitted a third driver, the mean time to receive all the requested energy rose by 114 minutes if they could stay until completion. The intervals use 5,000 bootstrap resamples of the 96 paired batches.

A different sharing rule illustrates the choice an operator faces at the same connection rating. Suppose the two original drivers retain 7.2~kW each and the third starts drawing power as soon as the first of them finishes. If their requests are \(q_1,q_2,q_3\) and the departure window is \(H\) hours, the third driver receives \(\min\{q_3,\max(0,7.2H-\min(q_1,q_2))\}\)~kWh. Applied to the same requests, this rule preserves the two original completion times. At six hours it delivers 75.2~kWh per batch on average, compared with 63.2~kWh for two sockets and 80.3~kWh under equal sharing. None of the 73 third drivers finishes by six hours under this priority rule. Raising the available power to 21.6~kW instead preserves the original drivers' charging times and lets 18 of those 73 drivers finish. By eight hours the two equal-sharing configurations at 14.4~kW have similar mean completions (1.98 with two sockets and 2.00 with three), compared with 2.65 at 21.6~kW.

\section{Discussion and conclusions}\label{sec:discussion}

For a planner considering one additional socket, the most informative part of a booking record may be the list of alternatives that each driver could have used. It reveals, for example, that three drivers with different origins and budgets all depend on the same two sockets. A maximum matching identifies the resulting shortfall, and a single search from the unserved drivers finds every existing socket whose duplication would allow one more booking. Applying that test across batches gives an operator a reason for shortlisting a site and a set of requests against which the decision can be checked.

In the archived Washington network, the result depended on where drivers started as well as how far they could travel. With the original demand pattern and a 2~km allowance, an extra socket at Tivoli Square admitted a driver in 73 of 96 test batches and outperformed the comparison site under both street-routing conventions. With a 2.5~km allowance it helped in only one batch. When origins were concentrated around two centres, the few drivers left unserved had no acceptable port at all, and the search correctly found no socket worth duplicating: their shortage called for a new location, price or access rather than more capacity. Before relying on a site ranking, an operator therefore needs to know how closely the assumed origins, travel limits, tariffs and connector access reflect the people seeking to charge.

Even where a socket attracts another booking, the value of the booking depends on what the driver receives before leaving. With equal sharing at an assumed 14.4~kW, the third Tivoli socket increased energy delivery over six hours but reduced the number of completed requests, whereas a 21.6~kW connection improved both. Giving priority to the original bookings preserved their completion times, though the third driver then had to wait for power. These options would matter differently to a driver who needs a given amount of energy before the next trip and to one who can leave the car plugged in longer, so the available site power, the way it is shared and the cost of increasing it all belong in an investment appraisal.

The station locations and port counts come from a historical inventory, whereas the booking requests, prices, dwell times and available power are scenarios, so the independent test batches measure how consistently the screening procedure behaves under stated demand assumptions. To use it for an investment, an operator would need records of declined as well as accepted requests, including the alternatives drivers would actually consider, and, at a shortlisted site, arrival and departure times together with the power left for charging after other local loads. With those records, the same graph shows which drivers an extra socket would serve and whether the site could deliver what they need before they leave.

\section*{Author contributions}
All four authors contributed to conceptualization and methodology. Luca Ambrosino developed the software, curated the data, prepared the visualizations and wrote the original draft. Luca Ambrosino and Hong T. M. Chu carried out the formal analysis, investigation and validation. Laurent El Ghaoui and Giuseppe C. Calafiore supervised the research, and Giuseppe C. Calafiore also administered the project. Luca Ambrosino, Hong T. M. Chu and Giuseppe C. Calafiore reviewed and edited the manuscript.

\section*{Declaration of competing interest}
The authors declare that they have no known competing financial interests or personal relationships that could have appeared to influence the work reported in this paper.

\section*{Funding}
This research did not receive any specific grant from funding agencies in the public, commercial, or not-for-profit sectors.

\section*{Data and code availability}
The public replication archive contains the station inventory, Washington street network, registry queries for Tivoli Square, and the code and batch-level results for the reference experiments \cite{PlanningArchive2026}. The two-centre check uses the archived origin sampler with separate draws for the new locations. For test batch \(\ell=0,\ldots,95\), its random seed is the sequence \((34019,3,\ell,2)\), while all other inputs come from the corresponding reference batch. The priority calculation in Section~\ref{sec:power} uses the individual energy requests in the archived Tivoli session records. The accompanying supplement includes scripts and results for both checks and the script and artwork for Fig.~\ref{fig:radius}.

\section*{Declaration of generative AI and AI-assisted technologies in the manuscript preparation process}
During the preparation of this work the authors used Claude (Anthropic) and Codex (OpenAI) to improve the language and presentation of the manuscript and to assist with the implementation of the analysis code. The authors reviewed and verified all content, including every derivation and numerical result, and take full responsibility for the article.

\bibliographystyle{elsarticle-num}
\bibliography{charging_refs}

@article{Hall1935,
  title = {On Representatives of Subsets},
  volume = {s1-10},
  ISSN = {0024-6107},
  url = {http://dx.doi.org/10.1112/jlms/s1-10.37.26},
  DOI = {10.1112/jlms/s1-10.37.26},
  number = {1},
  journal = {Journal of the London Mathematical Society},
  publisher = {Wiley},
  author = {Hall,  P.},
  year = {1935},
  month = Jan,
  pages = {26–30}
}

@book{LovaszPlummer1986,
  author    = {Lov{\'a}sz, L{\'a}szl{\'o} and Plummer, Michael D.},
  title     = {Matching Theory},
  series    = {North-Holland Mathematics Studies},
  volume    = {121},
  publisher = {North-Holland},
  address   = {Amsterdam},
  year      = {1986},
  note      = {Reprinted by AMS Chelsea Publishing, Providence, RI, 2009}
}

@misc{opencage,
  author = {{OpenCage GmbH}},
  title  = {{OpenCage} Geocoding {API}},
  url    = {https://opencagedata.com/},
  note   = {Accessed: August 2026.}
}

@article{Kuhn1955,
  title = {The {Hungarian} method for the assignment problem},
  volume = {2},
  ISSN = {1931-9193},
  url = {http://dx.doi.org/10.1002/nav.3800020109},
  DOI = {10.1002/nav.3800020109},
  number = {1-2},
  journal = {Naval Research Logistics Quarterly},
  publisher = {Wiley},
  author = {Kuhn,  H. W.},
  year = {1955},
  month = Mar,
  pages = {83–97}
}

@misc{USA_charge_price,
  author       = {{AAA Fuel Prices}},
  title        = {{EV} Charging Prices},
  year         = {2025},
  url          = {https://gasprices.aaa.com/ev-charging-prices/},
  note         = {Accessed: June 2026}
}

@misc{USA_charger_types,
  author       = {{U.S. Department of Transportation}},
  title        = {Charger Types and Speeds},
  year         = {2025},
  url          = {https://www.transportation.gov/rural/ev/toolkit/ev-basics/charging-speeds},
  note         = {Accessed: June 2026}
}

@book{Burkard2009,
title = "Assignment Problems",
author = "Rainer Burkard and Mauro Dell'Amico and Silvano Martello",
year = "2009",
language = "English",
isbn = "978-0-898716-63-4",
publisher = "Society for Industrial and Applied Mathematics",
edition = "1",
}

@misc{census_geocoder,
  author       = {{U.S. Census Bureau}},
  title        = {Census Geocoder: Batch Address Processing},
  howpublished = {\url{https://geocoding.geo.census.gov/geocoder/locations/addressbatch}},
  note         = {Benchmark \texttt{Public\_AR\_Current}. Accessed: September 2026},
  year         = {2026}
}

@article{Hopcroft1973,
  title = {An {$n^{5/2}$} algorithm for maximum matchings in bipartite graphs},
  volume = {2},
  ISSN = {1095-7111},
  url = {http://dx.doi.org/10.1137/0202019},
  DOI = {10.1137/0202019},
  number = {4},
  journal = {SIAM Journal on Computing},
  publisher = {Society for Industrial \& Applied Mathematics (SIAM)},
  author = {Hopcroft,  John E. and Karp,  Richard M.},
  year = {1973},
  month = Dec,
  pages = {225–231}
}

@article{Rizopoulos2025,
  title = {Extending electric bus charging infrastructure considering charging scheduling and energy pricing},
  volume = {176},
  ISSN = {0968-090X},
  url = {http://dx.doi.org/10.1016/j.trc.2025.105141},
  DOI = {10.1016/j.trc.2025.105141},
  journal = {Transportation Research Part C: Emerging Technologies},
  publisher = {Elsevier BV},
  author = {Rizopoulos,  Dimitrios and Gkiotsalitis,  Konstantinos},
  year = {2025},
  month = jul,
  pages = {105141}
}

@article{Parent2024,
  author = {Parent, Pierre-Luc and Carvalho, Margarida and Anjos, Miguel F. and Atallah, Ribal},
  title = {Maximum flow-based formulation for the optimal location of electric vehicle charging stations},
  journal = {Networks}, volume = {84}, number = {2}, pages = {109--131}, year = {2024},
  doi = {10.1002/net.22219}
}

@article{Campana2021,
  author = {Campa{\~n}a, Miguel and Inga, Esteban and C{\'a}rdenas, Jorge},
  title = {Optimal Sizing of Electric Vehicle Charging Stations Considering Urban Traffic Flow for Smart Cities},
  journal = {Energies}, volume = {14}, number = {16}, pages = {4933}, year = {2021},
  doi = {10.3390/en14164933}
}

@misc{AFDCstations,
  author = {{U.S. Department of Energy, Alternative Fuels Data Center}},
  title = {Alternative Fueling Station Locator},
  url = {https://afdc.energy.gov/stations}, note = {Accessed: October 2026}
}

@techreport{USDOTtime2026,
  author = {{U.S. Department of Transportation}},
  title = {Benefit-Cost Analysis Guidance for Discretionary Grant Programs, 2026 Update},
  institution = {Office of the Secretary of Transportation},
  year = {2025}, month = dec,
  url = {https://www.transportation.gov/grants/dot-navigator/benefit-cost-analysis-guidance-discretionary-grant-programs}
}

@misc{DDOTblocks,
  author = {{District Department of Transportation}},
  title = {Roadway Block, {District of Columbia} geographic information system},
  year = {2026},
  url = {https://catalog.data.gov/dataset/roadway-block}, note = {Accessed: November 2026}
}

@article{Clopper1934,
  author = {Clopper, C. J. and Pearson, E. S.},
  title = {The Use of Confidence or Fiducial Limits Illustrated in the Case of the Binomial},
  journal = {Biometrika},
  volume = {26}, number = {4}, pages = {404--413}, year = {1934},
  doi = {10.1093/biomet/26.4.404}
}

@techreport{DDOTDeployment2023,
  author = {{District Department of Transportation}},
  title = {{District of Columbia Plan for Electric Vehicle Infrastructure Deployment}},
  institution = {Government of the District of Columbia},
  year = {2023},
  note = {29th September update, p.~51, station 167946},
  url = {https://www.arcgis.com/sharing/rest/content/items/bf5c02fb79db4e52a385116ebe0a576e/data}
}

@misc{TivoliRegistry2026,
  author = {{National Laboratory of the Rockies}},
  title = {{Alternative Fuel Stations}: lookup for station 167946 and search at the archived {Tivoli Square} coordinates},
  year = {2026},
  note = {Queried November 22, 2026. Requests and responses accompany the replication data},
  url = {https://developer.nlr.gov/docs/transportation/alt-fuel-stations-v1/}
}

@article{Crouse2016,
  author = {Crouse, David F.},
  title = {On implementing {2D} rectangular assignment algorithms},
  journal = {IEEE Transactions on Aerospace and Electronic Systems},
  year = {2016},
  volume = {52},
  number = {4},
  pages = {1679--1696},
  doi = {10.1109/TAES.2016.140952}
}

@article{ClementNyns2010,
  author = {Clement-Nyns, Kristien and Haesen, Edwin and Driesen, Johan},
  title = {The impact of charging plug-in hybrid electric vehicles on a residential distribution grid},
  journal = {IEEE Transactions on Power Systems},
  volume = {25}, number = {1}, pages = {371--380}, year = {2010},
  doi = {10.1109/TPWRS.2009.2036481}
}

@article{Lee2021ACN,
  author = {Lee, Zachary J. and Lee, George and Lee, Ted and Jin, Cheng and Lee, Rand and Low, Zhi and Chang, Daniel and Ortega, Christine and Low, Steven H.},
  title = {Adaptive charging networks: A framework for smart electric vehicle charging},
  journal = {IEEE Transactions on Smart Grid},
  volume = {12}, number = {5}, pages = {4339--4350}, year = {2021},
  doi = {10.1109/TSG.2021.3074437}
}

@misc{TitsCompanion2026,
      title={Joint Reservation of Electric Vehicle Charging Ports: Who Benefits, and Is It Worth Delaying Confirmation?}, 
      author={Ambrosino, Luca and Chu, Hong T. M. and El Ghaoui, Laurent and Calafiore, Giuseppe C.},
      year={2026},
      eprint={2611.37437},
      archivePrefix={arXiv},
      primaryClass={math.OC},
      url={https://arxiv.org/abs/2611.37437}, 
}

@article{Raviprabhakaran2026,
  author  = {Vijay Raviprabhakaran and Kotireddy Gopu and
             Phaninder Reddy Kolipaka and Aadi Tirumalesh},
  title   = {A multilayer data-driven framework for sustainable planning of
             electric vehicle charging infrastructure and distribution
             network expansion in smart cities},
  journal = {Sustainable Energy, Grids and Networks},
  volume  = {46},
  pages   = {102183},
  year    = {2026},
  doi     = {10.1016/j.segan.2026.102183}
}

@article{Liuzza2026,
  author  = {Davide Liuzza and Elisa Mostacciuolo and Valerio Mariani and
             Luigi Iannelli and Francesco Vasca and Giuseppe Silano},
  title   = {Optimal online management of vehicle-to-grid charging in
             corporate parking facilities},
  journal = {Sustainable Energy, Grids and Networks},
  volume  = {46},
  pages   = {102205},
  year    = {2026},
  doi     = {10.1016/j.segan.2026.102205}
}

@article{Nijenhuis2025,
  author  = {Bart Nijenhuis and Gerwin Hoogsteen and Johann L. Hurink},
  title   = {Congestion-aware multi-objective scheduling and control for a
             user-centered {EV} charging hub},
  journal = {Sustainable Energy, Grids and Networks},
  volume  = {42},
  pages   = {101656},
  year    = {2025},
  doi     = {10.1016/j.segan.2025.101656}
}

@techreport{IEA2026,
  author      = {{International Energy Agency}},
  title       = {Global {EV} Outlook 2026},
  institution = {International Energy Agency},
  address     = {Paris},
  year        = {2026},
  url         = {https://www.iea.org/reports/global-ev-outlook-2026}
}

@article{Bragatto2023,
  author  = {T. Bragatto and F. Carere and M. Cresta and F. M. Gatta and
             A. Geri and M. Maccioni and M. Paulucci},
  title   = {Developing a public {EV} charging infrastructure in a {DSO}'s
             perspective: Hosting capacity assessment and grid reinforcements
             on a real case study},
  journal = {Electric Power Systems Research},
  volume  = {221},
  pages   = {109463},
  year    = {2023},
  doi     = {10.1016/j.epsr.2023.109463}
}

@article{Zhang2025,
  author  = {Hongyang Zhang and Jinrui Gong and Wei Tang and
             Zhenyu Mei and Chi Feng},
  title   = {Electric vehicles shared charging and parking: A reservation-based
             dynamic rolling allocation framework considering unpunctuality},
  journal = {Transportation Research Part C: Emerging Technologies},
  volume  = {179},
  pages   = {105259},
  year    = {2025},
  doi     = {10.1016/j.trc.2025.105259}
}

@article{Schettini2023Expansion,
  author  = {Tommaso Schettini and Mauro Dell'Amico and Francesca Fumero and
             Ola Jabali and Federico Malucelli},
  title   = {Locating and sizing electric vehicle chargers considering multiple technologies},
  journal = {Energies},
  volume  = {16},
  number  = {10},
  pages   = {4186},
  year    = {2023},
  doi     = {10.3390/en16104186}
}

@article{Wang2025Expansion,
  author  = {Jingbo Wang and Harshal D. Kaushik and Roshni Anna Jacob and Jie Zhang},
  title   = {Spatiotemporal planning of electric vehicle charging infrastructure:
             Demand estimation and grid-aware optimization under uncertainty},
  journal = {iScience},
  volume  = {28},
  number  = {9},
  pages   = {113368},
  year    = {2025},
  doi     = {10.1016/j.isci.2025.113368}
}

@misc{PlanningArchive2026,
  author = {Ambrosino, Luca and Chu, Hong T. M. and El Ghaoui, Laurent and Calafiore, Giuseppe C.},
  title = {Charging-port assignment for electric vehicles: Data and code for the {Washington} case study},
  year = {2026},
  howpublished = {GitHub, archived revision 7388504},
  url = {https://github.com/beppe969/charge_station_selection/tree/7388504caa8cc9bb1b5661472ba82f2786fb7b45}
}
\end{document}